\documentclass{article}
\usepackage[T1]{fontenc}
\usepackage[margin=1.5in]{geometry}
\usepackage{graphicx} %
\usepackage[round]{natbib}
\usepackage[dvipsnames]{xcolor} %
\usepackage{siunitx}
\usepackage{booktabs}
\usepackage{amsmath}
\usepackage{amsfonts}
\usepackage{rotating}
\usepackage{adjustbox}
\usepackage{float}
\usepackage{algorithm}
\usepackage{algpseudocode}
\usepackage{hyperref}

\usepackage[normalem]{ulem}

\newcommand{\midtilde}{\raisebox{0.5ex}{\texttildelow}}

\usepackage[capitalise,noabbrev,nameinlink]{cleveref}

\newcommand{\natoms}{N_{\mathrm{atoms}}} %
\newcommand{\nres}{L}     %
\newcommand{\kB}{k_{\mathrm{B}}}         %
\newcommand{\Tmin}{T_{\min}}             %
\newcommand{\Tmax}{T_{\max}}             %
\newcommand{\kappaD}{\kappa_{\mathrm{D}}} %
\newcommand{\pbound}{p_{\mathrm{bound}}} %
\newcommand{\NCPR}{\mathrm{NCPR}}        %
\newcommand{\FCR}{\mathrm{FCR}}          %
\newcommand{\SCD}{\mathrm{SCD}}          %
\providecommand{\midtilde}{\raisebox{0.5ex}{\texttildelow}}
\DeclareSIUnit{\molar}{M}
\DeclareSIUnit\calorie{cal}

\usepackage{authblk}
\title{Massively Parallel Simulation of Peptide Interactions}

\author[1,2,3,*]{Charlie B. Tan}
\author[4,$\dagger$]{Sebastian Pujalte Ojeda}
\author[4,$\dagger$]{Alex Abrudan}
\author[5]{\mbox{Saifuddin Syed}}
\author[4]{Michele Vendruscolo}
\author[4]{Tuomas P. J. Knowles}
\author[1,6]{\mbox{Michael M. Bronstein}}
\author[6]{Alexander Tong}
\affil[1]{Department of Computer Science, University of Oxford}
\affil[2]{Département de Mathématiques et de Statistique, Université de Montréal}
\affil[3]{Mila -- Quebec AI Institute}
\affil[4]{Yusuf Hamied Department of Chemistry, University of Cambridge}
\affil[5]{Department of Statistics, University of British Columbia}
\affil[6]{AITHYRA}
\affil[*]{Correspondence to: \texttt{charlie.tan@cs.ox.ac.uk}}
\affil[$\dagger$]{S.P.O. and A.A. contributed equally}
\date{}

\begin{document}

\maketitle

\begin{abstract}
Large-scale simulation datasets offer insight into the relationship between peptide sequence, conformation, and interaction. However, computational cost has largely limited existing all-atom peptide datasets to short, isolated chains. Here we introduce Replix, an implementation of replica exchange molecular dynamics that enables concurrent simulation of many distinct molecular systems on graphics processing units. Using Replix, we generate ReplixDB, a dataset of 277,886 all-atom implicit-solvent simulations of 233,179 systems, including 127,340 dimers, at an estimated 93\% lower cost than equivalent simulations with OpenMM / OpenMMTools. Chains range from 1 to 20 residues in length, with dimers covering all length pairings. The dataset spans naturally occurring sequences and sparsely populated regions of sequence space, and includes 28,344 point mutants. To probe sensitivity to the choice of force field, we simulate 19\% of the systems with two force fields, finding substantial differences in predicted chain compaction and intermolecular association. Replix and ReplixDB are openly available and provide a basis for developing physics-based and machine-learning methods to predict peptide conformations and interactions from sequence.
\end{abstract}

\section{Introduction}

Peptides play important roles in biological signalling and are a fast-growing class of therapeutics. Central processes, including blood pressure regulation \citep{forrester2018angiotensin} and inflammatory signalling \citep{steinhoff2014tachykinins}, are modulated by short peptides. Furthermore, the study of peptides offers insight into the behaviour of longer proteins: short linear motifs can mediate recognition of molecular partners \citep{davey2012attributes}, whilst local sequence features shape the conformational ensembles of intrinsically disordered regions \citep{tesei2024conformational}. Of particular biomedical interest, short fragments of five to seven residues from amyloid-\(\beta\), islet amyloid polypeptide, and TDP-43 can form core recognition motifs and drive assembly into amyloid-like structures \citep{balbach2000amyloid,westermark1990pinpointing,guenther2018atomic}, a process that underlies the onset and development of many neurodegenerative and metabolic diseases \citep{knowles2014amyloid,gremer2017fibril,michaels2023amyloid,westermark2011islet}. Understanding how sequence controls peptide conformation, interactions, and assembly is therefore critical for explaining biological function and malfunction, and for therapeutic design. However, systematic experimental study of the conformational ensembles and interaction potentials for short chains is often challenging, and the vast space of peptide interactions remains largely uncharacterised.

Physics-based simulation offers a route to explore this space \emph{in silico}. By integrating the equations of motion, the conformational ensembles and intermolecular contacts underlying peptide behaviour can be resolved. Simulation has two sources of error: the force field, which approximates the true potential energy surface, and incomplete sampling of that force field. Sampling efficiency is limited by slow kinetic transitions; prolyl bond isomerisation, for example, has a barrier of approximately \SI{20}{\kilo\calorie\per\mole} \citep{side-chain-effects} and thus a half-life of seconds to minutes, far beyond the microseconds accessible to routine simulation \citep{gotz2012routine}. Machine-learned interatomic potentials have driven rapid progress on force-field accuracy \citep{behler2007generalized,wood2026family}, but sampling has advanced more slowly, and without converged simulations the errors of a force field ensemble cannot be isolated or addressed. In this work we focus on sampling, using classical force fields with implicit solvent \citep{improved-generalized,differentiable-simulation}, which represents the solvent as an analytic continuum and reduces cost enough to sample many systems at a greater depth.

A dataset spanning many sequences and dimer pairings would allow conformational
diversity and interaction propensity to be compared directly across sequence
space. It would further provide an invaluable resource for data-intensive methods seeking to accelerate molecular sampling \citep{noe2019boltzmann,klein2024transferable}, and the direct prediction of peptide properties \citep{guntuboina2023peptidebert}. Existing simulation datasets leave crucial gaps in both the diversity of peptide systems and the depth of sampling. The largest focus on folded domains \citep{mirarchi2024mdcath,vander2024atlas,siebenmorgen2024misato,lewis2025scalable}, whilst peptide datasets such as Timewarp \citep{klein2023timewarp}, MDGen
\citep{jing2024generative} and ManyPeptidesMD \citep{tan2026amortized} cover
only single chains of at most eight residues. All three peptide datasets use single-temperature molecular dynamics (MD), prone to long dwell periods in metastable states. The largest all-atom dataset
of peptide dimers, to our knowledge, comprises approximately 1,200 systems formed from single amino acids and dipeptides \citep{charron2025navigating}. These limitations motivate a dataset that combines broad coverage of sequences and pairings with enhanced sampling.%

Given the limited per-sequence budget afforded when handling hundreds of thousands of systems, we turn to replica exchange molecular dynamics (REMD) for our data collection. Our implementation, Replix,\footnote{Code: \url{https://github.com/transferable-samplers/replix}} conducts the full REMD algorithm on the graphics processing unit (GPU), batching over systems of varying size and topology, with throughput gains over an OpenMM \citep{eastman2024openmm} / OpenMMTools \citep{openmmtools_0.23.1} baseline ranging from \midtilde75-fold at 100 atoms to \midtilde5-fold at 850 atoms (\cref{fig:speedup-vs-atoms}). Using Replix we generate ReplixDB:\footnote{Data: \url{https://huggingface.co/datasets/transferable-samplers/replixdb}} 277,886 simulations of 233,179 systems with chains of 1 to 20 residues, including 127,340 dimers. Sequences are selected to cover both natural and extreme regions of a 35-dimensional descriptor space. To ensure a supply of separated macrostates in spite of large energy barriers, temperature ladders reach up to \SI{1000}{\kelvin}, at which prolyl isomerisation occurs on the nanosecond timescale. With a fixed budget, we prioritise breadth over the convergence of any single system: ReplixDB is sampled more deeply than prior peptide datasets, but not every system reaches equilibrium, a trade-off suited to force field and learned sampler development. Where converged ensembles are needed, Replix makes them correspondingly cheaper to obtain, and provides a performant modern implementation of classical enhanced samplers against which the progress of learned samplers can be compared.

\section{Replix}

\begin{figure}[t]
    \centering
    \includegraphics[width=\textwidth]{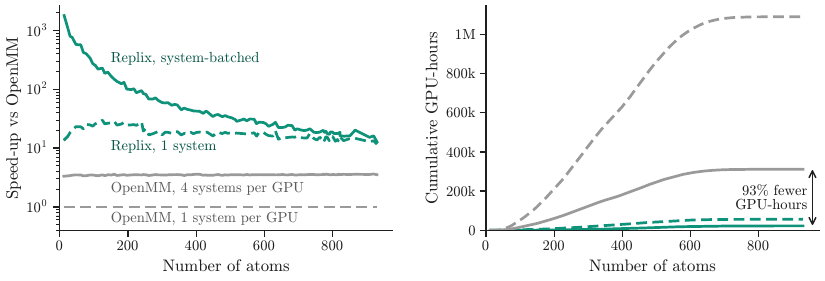}
    \caption{{\bf Replix achieves a large throughput increase over OpenMM / OpenMMTools}. Left: the increase in throughput (\(\text{replicas} \times \text{steps}\)) relative to OpenMM running one system (all replicas) per GPU. Right: the estimated simulation cost for the ReplixDB simulation set in GPU-hours, as a cumulative function of atom count. We observe a 93\% decrease in simulation cost compared to OpenMM running four systems per GPU via MPS. Both figures assume the production ladder and an NVIDIA L40S GPU. In practice ReplixDB was simulated on a mixture of GPU types, requiring approximately 25,000 GPU-hours.}
    \label{fig:speedup-vs-atoms}
\end{figure}

Replix implements the target force fields and implicit-solvent models in JAX \citep{jax2018github}. This enables, as in JAX MD \citep{jaxmd2020}, the force field invocations to be batched over replicas of a single system via \texttt{vmap}. However, Replix extends beyond JAX MD with the following contributions: (i) support (via padding) for batched evaluations over systems of varying size and topology, (ii) fused Pallas kernels for the force and constraint evaluations, and (iii) a fully on-device REMD simulation loop, avoiding host-synchronisation overhead. Relative to an OpenMM \citep{eastman2024openmm} / OpenMMTools \citep{openmmtools_0.23.1} CUDA reference, with four processes sharing each GPU via the NVIDIA Multi-Process Service (MPS), system-batched Replix achieves \midtilde75-fold higher throughput at 100 atoms, falling to \midtilde5-fold at 850 atoms (\cref{fig:speedup-vs-atoms}). For further details on batching and throughput measurements see \cref{app:replix}.

\paragraph{System batching} We apply a nested \texttt{vmap} over both systems and replicas. This requires rectangular arrays, hence every system is padded with ghost atoms and ghost replicas to the largest in the batch. The ghost atoms carry no mass and do not interact with any force field term, and the ghost replicas do not participate in the REMD algorithm. This padding is wasted computation, which can be limited by assigning systems with similar atom and replica counts to the same batch.

\paragraph{Pallas kernels} After system batching, simulation via a dense Accelerated Linear Algebra (XLA) implementation of the force field was found to be memory-bound. Benchmarking identified that XLA's compiled kernels wrote several intermediate pairwise \(\natoms \times \natoms\) arrays to GPU memory and read them back. This memory traffic is avoided with fused Pallas kernels that accumulate pair terms in registers, such that pairwise intermediates are not written to the global GPU memory. Whilst this fusion implies that terms are recomputed, this increase in arithmetic can be mitigated by exploiting the symmetry of certain pair operations, leading to an overall increase in simulation throughput. Pallas further enables tiles exceeding the \SI{2}{\nm} non-bonded cutoff to be skipped dynamically; XLA does not readily enable computation to be dynamically skipped. The bonded terms and SHAKE/RATTLE \citep{ryckaert1977shake,andersen1983rattle} constraint solves are similarly implemented and fused via Pallas.
    
\paragraph{On-device loop} Given batching and fast force kernels, the cost of host--device synchronisation becomes non-negligible. As this cost is incurred once per swap attempt, it is particularly costly with a short swap interval. An early benchmark found a host-driven implementation to leave the GPU idle 10--15\% of the time at an interval of 125 integration steps. Replix therefore runs the full REMD pipeline on-device: propagation, swap logic, velocity rescaling, and NaN retries all proceed without host synchronisation, with frames collected in a pre-allocated on-device buffer. A single \texttt{lax.scan} therefore runs a full chunk of iterations, and the host is synchronised only for checkpointing and output.

\section{Simulation setup}

In this section we discuss the simulation configuration used for ReplixDB. This includes the choice of force field, restraints, constraints, initialisation, and REMD parameters. The setup was designed to provide fast, stable draws from the target density with a limited budget, without necessarily seeking to converge all systems to equilibrium.

\subsection{Force fields}

The choice of force field is a critical design decision for the collection of a dataset. Modern force fields including \texttt{ff19SB} \citep{tian2020ff19sb} and \texttt{CHARMM36m} \citep{huang2017charmm36m} are often tuned alongside explicit-solvent models, and have limited validation with implicit solvent. Another consideration is the tendency of force fields to overstabilise and overcompact proteins, which is undesirable given the vast majority of peptides are disordered. We therefore utilise the following force fields:
\begin{enumerate}
    \item We follow \citet{simulations-for} in using the \texttt{ff14SBonlysc} \citep{amber14} force field with the \texttt{GBNeck2} \citep{improved-generalized} implicit-solvent model. \texttt{ff14SBonlysc} employs the backbone torsion parameters of \texttt{ff99SB} \citep{hornak2006ff99sb} and the updated side-chain torsion parameters of \texttt{ff14SB} \citep{maier2015ff14sb}.\footnote{\citet{simulations-for} note that the updated backbone torsion parameters of \texttt{ff14SB} are the result of empirical corrections in explicit solvent, hence they are omitted.} We note that \texttt{ff14SBonlysc} with \texttt{GBNeck2} is recommended in the Amber 2025 reference manual for implicit-solvent simulations of folded proteins \citep{amber2025}. 
    \item The \texttt{GB99dms} \citep{differentiable-simulation} force field, tuned from \texttt{a99SB-disp} and \texttt{GBNeck2} with differentiable molecular simulation against explicitly solvated \texttt{a99SB-disp}, itself developed for folded and disordered proteins \citep{developing-a}.
\end{enumerate}
We thus have two modern force fields that can be considered good practice for both folded and disordered proteins. As both force fields are defined with a corresponding implicit solvation model, we will hereafter refer to them simply as \texttt{ff14SBonlysc} and \texttt{GB99dms}. We note that \texttt{GB99dms} was tuned with a Debye--H\"uckel screening parameter \(\kappaD\) of \SI{0.7}{\per\nano\metre}, giving an effective salt concentration of \SI{85}{\milli\molar} at \SI{300}{\kelvin}, hence for consistency we apply the same to \texttt{ff14SBonlysc}. Both force fields include the analytical continuum electrostatics (ACE) non-polar solvation term \citep{schaefer1998solution}, which is the OpenMM default for \texttt{GBNeck2} and was enabled in the tuning of \texttt{GB99dms}.

\paragraph{Restraints} To both force fields we apply flat-bottom restraints to (i) the chiral centre improper torsions and (ii) the backbone torsion angle \(\omega\), restrained to \(180^\circ\), for all residues except proline. The chiral centre restraints are employed to prevent a force field artefact commonly observed in high-temperature REMD, in which the improper torsion term maintaining chirality is insufficient to prevent chiral flips \citep{schreiner2011stereochemical}. Similar issues occur in learned samplers, which need not converge via physical barrier crossing, leading to the sampling of configurations that are not accessible without breaking of covalent bonds \citep{havens2025adjoint}. For dimers, a flat-bottom restraint on the distance between the chain centres of mass holds the two chains at a finite concentration. See \cref{app:restraints} for details.

The \(\omega = 180^\circ\) (\textit{trans}) restraint is applied to reflect the strong preference of non-prolyl bonds towards their \textit{trans} isomer; whilst prolyl bonds in peptides have \(\omega = 0^\circ\) (\textit{cis}) populations of up to 37\% \citep{side-chain-effects},\footnote{Albeit heavily dependent on the preceding residue, and the length of the peptide \citep{propensity-for}.} the non-prolyl bonds have significantly lower populations of around 0.3\% \citep{barriers-to}. Equilibrating a peptide would thus mean sampling a combinatorial set of rare \textit{cis} isomers, each with a population of order 0.3\% and separated from the \textit{trans} state by a \midtilde\SI{20}{\kilo\calorie\per\mole} barrier. Given the limited per-sequence budget we simplify the sampling task by restraining the non-prolyl bonds to the \textit{trans} isomer, removing the \textit{cis} non-prolyl states from the ensemble, a small bias we accept for efficiency. Owing to their larger observed \textit{cis} populations, and their biophysical relevance, the prolyl bonds are left unrestrained. We note that classical force fields, including the \texttt{a99SB-disp} against which \texttt{GB99dms} was tuned, struggle to recover prolyl \textit{cis} isomers \citep{pettitt2024integrative}, and are not commonly tuned for this purpose. Given the importance of prolyl isomerisation to the conformational ensembles of disordered peptides and proteins, in this work we prefer an imperfect but present \textit{cis} population over a complete absence.

\subsection{Replica exchange configuration}

Beyond force field selection, REMD exposes a number of design choices, which we discuss in this subsection. See \cref{app:released-data} for details on released data.

\paragraph{Dynamics} We integrate with the Langevin middle scheme \citep{zhang2019lfmiddle}. We follow the parameters employed to validate \texttt{GB99dms} \citep{differentiable-simulation}: friction coefficient $\gamma = \SI{1}{\per\ps}$, length constraints on all bonds involving hydrogen, and truncation of non-bonded interactions at \SI{2}{\nm}. We deviate from \citet{differentiable-simulation} by using a hydrogen mass repartitioning factor of 3 (as opposed to 2), which enables stable integration at a temperature-dependent time step of $\Delta t(T) = \SI{4}{\fs} \times \sqrt{\SI{300}{\kelvin}/T}$ \citep{nagai2014mass}, rounded down to a multiple of \SI{0.25}{\fs}; this keeps the time step at or below $1/\sqrt{T}$ scaling and reduces the simulation time steps to a finite set of values.

\paragraph{Swap attempts} We use the deterministic even--odd (DEO) swap attempt scheme \citep{okabe2001replica, syed2022non}. Deterministic even--odd swaps improve the round-trip rate of REMD samplers by avoiding the random-walk diffusion of random swap proposals. We propose a swap every 125 integration steps, corresponding to \SI{0.50}{\ps} at \SI{4}{\fs} and \SI{0.25}{\ps} at \SI{2}{\fs}. This value was conservatively informed by the findings of \citet{sindhikara2010exchange}, who report frequent swap attempts to benefit REMD convergence. At successful swaps we apply velocity rescaling, without which the rung temperatures drift from their intended values.\footnote{We note that OpenMMTools does not apply velocity rescaling.} %

\begin{figure}[t]
    \centering
    \includegraphics[width=\textwidth]{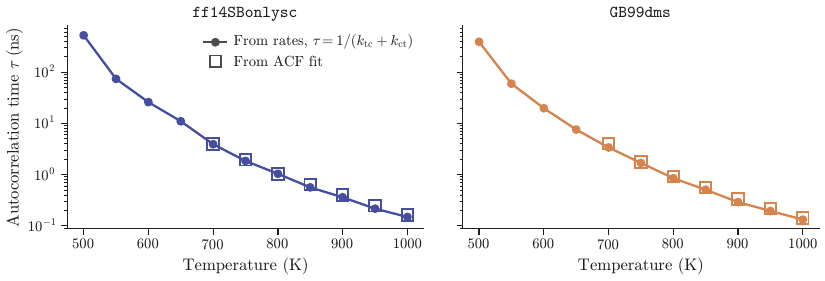}
    \caption{{\bf High-temperature simulation is required for tractable supply of prolyl-bond isomers.} Ac-AWPAK-NH\(_2\) \citep{side-chain-effects} simulated with a \SI{2}{\fs} time step over a range of temperatures: 64 independent trajectories of \SI{40}{\ns} each per temperature (256 at \SI{500}{\kelvin} and \SI{550}{\kelvin}). Autocorrelation time of the \textit{cis}/\textit{trans} state of the Trp--Pro bond, for \texttt{ff14SBonlysc} (left) and \texttt{GB99dms} (right). Filled circles: $\tau = 1/(k_{\mathrm{tc}} + k_{\mathrm{ct}})$, from the number of \textit{trans}$\to$\textit{cis} and \textit{cis}$\to$\textit{trans} transitions per unit time. Open squares: from an exponential fit to the autocorrelation function of the \textit{cis}/\textit{trans} state, shown from \SI{700}{\kelvin}, where the function decays within the \SI{10}{\ns} lag window. The two agree to within \midtilde 15\% from \SI{750}{\kelvin} onwards. The autocorrelation time falls from \midtilde\SI{450}{\ns} at \SI{500}{\kelvin} to \midtilde\SI{0.15}{\ns} at \SI{1000}{\kelvin}.}
    \label{fig:xpro-tau}
\end{figure}

\paragraph{Temperature} To our best knowledge, once restraints are applied, prolyl \textit{cis}/\textit{trans} isomerisation is the highest energy barrier separating metastable states. For the isomeric state to be sampled successfully, its autocorrelation time $\tau$ at the hot rungs must be short compared with the simulation length. \Cref{fig:xpro-tau} shows that $\tau$ falls exponentially with temperature for Ac-AWPAK-NH\(_2\): from \midtilde \SI{450}{\ns} at \SI{500}{\kelvin} to \midtilde \SI{0.15}{\ns} at \SI{1000}{\kelvin}. At \SI{1000}{\kelvin} each nanosecond spans approximately seven autocorrelation times, hence the isomeric state can be sampled in practical timescales; we therefore take \SI{1000}{\kelvin} as our maximum. We note that, considering a 125-step interval at \SI{2}{\fs} steps, the minimum dwell time (\SI{0.25}{\ps}) is far shorter than $\tau$; this means we cannot consider every top-rung excursion to have decorrelated the isomeric state, and must rely on the aggregate dwell of the many replicas in hot rungs.

\paragraph{Ladder} We use a geometric temperature ladder of $\bigl\lceil 1.55\sqrt{\natoms}\,\bigr\rceil$ rungs, rounded to the nearest \SI{0.1}{\kelvin}. The endpoints are drawn per system: $\Tmin$ from a triangular distribution on \SIrange{295}{310}{\kelvin} with mode \SI{300}{\kelvin}, and $\Tmax$ on \SIrange{975}{1000}{\kelvin} with density rising linearly to \SI{1000}{\kelvin}, such that the ladder is not a deterministic map of atom count.

\paragraph{Initialisation} We commence with a \texttt{tleap}-generated Protein Data Bank (PDB) file, and perform energy minimisation. For dimers, one chain is first translated away from the other until no two atoms of different chains lie within \SI{0.45}{\nm}. In a few cases the default positions of the PDB file are minimised into a strained structure, in which case we repeat minimisation from a polyproline~II (PPII) backbone conformation. Each replica is then annealed independently: heated from its coldest rung to \SI{1000}{\kelvin} over 25,000 integration steps, held there for 200,000 steps, and cooled to its own target temperature over 150,000 steps. This cycle is performed such that even the low-temperature rungs, whilst not at equilibrium, have decorrelated from their initial structure. This is particularly important for the largest systems, which are not expected to make many round trips in the simulation budget, and whose low-temperature rungs cannot be guaranteed to receive arrivals from the hot rungs.

\paragraph{Simulation length} Round-trip rates fell steeply with system size in early tests (roughly as the $-3.3$ power of the residue count); we thus run systems with fewer than 25 residues for $3.125 \times 10^{6}$ integrator steps per replica and those with at least 25 residues for $6.25 \times 10^{6}$ steps (\SI{12.5}{\ns} and \SI{25}{\ns} at a \SI{4}{\fs} time step, respectively).

\section{Constructing a set of diverse systems}
\label{sec:systems}

ReplixDB seeks to enable the study and modelling of diverse peptide conformational ensembles and intermolecular interactions. Ideally, systems would be selected to span different degrees of chain compaction, secondary-structure preferences, conformational heterogeneity and, in the case of dimers, intermolecular association. However, these properties are generally unknown prior to simulation; we therefore use physicochemical sequence descriptors and experimentally observed structural preferences as complementary proxies for diversity in peptide conformational and interaction
behaviour. For further details see \cref{app:sequence-selection}.

\paragraph{Budget} The cost of integration scales as approximately \(\natoms^{2}\), and the number of replicas required by our geometric ladder grows as \(\sqrt{\natoms}\). The per-system cost thus scales approximately as \(\natoms^{2.5}\). For a fixed budget, the system count would be maximised by choosing only short chains, but these lack the higher-order interactions present in larger peptides. We therefore allocate compute to each \((L_1,L_2)\) length pairing approximately in proportion to \((L_1 + L_2)^2\), as a balance between system size and total count.

\subsection{Chain sampling}

\begin{figure}[t]
    \centering
    \includegraphics[width=\textwidth]{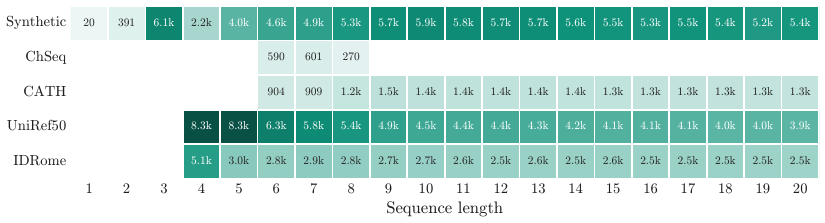}
    \caption{{\bf The source distribution of ReplixDB's constituent chains.} These are later assigned one or more system-level roles: monomer, homodimer or heterodimer chain. The simulated systems are then constructed from the role-assigned chains.}
    \label{fig:chain-source}
\end{figure}

A single set of chains supplies both the monomer systems and the chains for the dimers. A total of 187,622 chains are selected in a sequence-driven process: 56,338 uniformly from natural sequences, 65,585 natural sequences selected for diversity, and 65,699 selected for diversity from natural and synthetic sequences together. An additional 20,861 are selected from structural sources. The final source distribution of the selected chains is presented in \cref{fig:chain-source}. The procedure is described in greater depth in \Cref{app:pool,app:descriptors,app:minimax,app:structural}.

\paragraph{Short sequences} Chains of one and two residues are few enough to simply enumerate fully; 6,088 of the possible 8,000 tripeptides are uniformly sampled.

\begin{figure}[t]
    \centering
    \includegraphics[width=\textwidth]{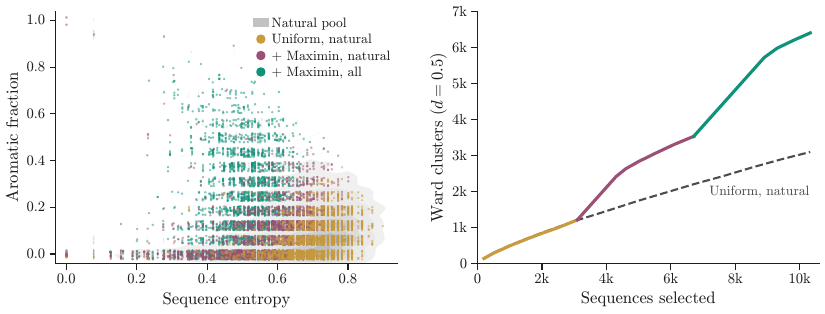}
    \caption{{\bf Maximin selection over natural and synthetic sources extends descriptor-space coverage beyond natural uniform.} Sequence-driven selection of 10,327 chains at \(L = 16\). Left: selected sequences grouped by stage in which they were chosen, shown along two of the 35 sequence descriptors used in the maximin selection, overlaid on the density contours of the natural candidate pool (grey shading). Right: number of Ward \citep{ward1963hierarchical} clusters at distance cutoff \(d = 0.5\) in the full 35-dimensional descriptor space as sequences are added across the three stages, compared with a uniform draw across the available pool of natural sequences for that size (dashed line).}
    \label{fig:pca}
\end{figure}

\paragraph{Sequence-driven sampling} For each chain length from 4 to 20, sequences are selected with two goals: (i) reflect natural sequence statistics, and (ii) maximise coverage of a sequence descriptor/property space. A first batch of sequences is sampled uniformly from a pool of natural sequence fragments from IDRome \citep{tesei2024conformational} and UniRef50 cluster representatives \citep{suzek2015uniref}. To guide subsequent sampling, we construct sequence descriptors from amino-acid composition, residue patterning and various physicochemical properties. A second stage follows an iterative procedure, where sequences are selected from the natural pool to maximise the minimum distance (in descriptor space) to all previous sequences (maximin selection), filling in sparse regions of descriptor space with natural sequences. In the third stage, this procedure is continued with the candidate pool being extended to include a set of synthetic sequences, filling regions of descriptor space rarely occupied by natural sequences. An example of this procedure is illustrated in \Cref{fig:pca}.

\paragraph{Structure-driven sampling} The sequence descriptors carry no explicit structural information. To ensure coverage of secondary-structure propensity, 20,861 chains are chosen from structural sources. We annotate CATH domains \citep{waman2025cath} with DSSP \citep{hekkelman2025dssp} secondary-structure assignments. We then draw windows of 6 to 20 residues, and assign each window to one of six classes: \(\beta\)-hairpin, helix, strand, PPII, turn, or other. Windows are sampled within each class by maximin selection over their secondary-structure content. The classes are then sampled proportionally to the square root of their natural frequencies, which flattens them without making them uniform. At \(L = 6\) to \(8\) we also include 1,461 chameleon sequences, which have been observed to manifest multiple secondary structures across PDB entries \citep{li2015chseq}.

\subsection{System allocation}

We proceed to arrange the selected sequences into systems for simulation. This involves applying terminal states, the pairing of heterodimers, and the application of mutations. Further details of this procedure are provided in \cref{app:system-alloc}.

\paragraph{Terminal chemistry} The N-terminus is either free / protonated (H-) or acetylated (Ac-). The C-terminus is either free / deprotonated (-OH), amidated (-NH\(_2\)), or \textit{N}-methylamidated (-NHMe), giving a total of six possible terminal chemistries. A chain of three or more residues carries a single chemistry into every system in which it appears, so that a peptide simulated alone and in a dimer is the same molecule. Natural sequences are windows of longer proteins, where a charged terminus would be a truncation artefact, so these are mostly capped at both ends (70\%), with fewer capped at one end (20\%) and a small zwitterionic set (10\%). Synthetic sequences are given a 40\%/40\%/20\% split. Chameleon sequences are always capped with Ac- and -NHMe. Given that they are so few, the single-residue and dipeptide chains have all terminal chemistries enumerated.

\paragraph{Role allocations} Each selected chain is assigned one or more roles: monomer, homodimer or heterodimer chain. The assignments overlap, such that the same peptide can be studied in multiple systems. Of the 83,803 monomer chains, 16,705 also appear in a dimer; of the 18,618 homodimer chains, 7,430 also appear in a heterodimer; and of the 130,197 heterodimer chains, 25,902 appear in two or more heterodimers. Heterodimers are organised into cells of chain lengths \((L_1,L_2)\), and each chain with the heterodimer role is assigned to a cell. Within each cell, chains are paired at random, rejecting only self-pairs and repeated pairs.

\paragraph{Extreme dimers} Although extreme sequences are present in the selected chains, random assignment rarely pairs two extreme sequences. The corners of pair space, such as two oppositely charged polyelectrolytes or two aromatic-rich chains, are thus sparsely sampled. We therefore add dimers constructed directly from the extreme families. In total 2,617 heterodimers and 232 homodimers are generated in this manner.

\paragraph{Mutations} To enable the study of the effect of mutations on conformational ensembles, we select a random subset of systems for mutation; only chains with at least four residues are eligible. In a homodimer both chains are mutated identically, whilst in a heterodimer one chain is mutated and the other is unchanged. For each selected system we uniformly choose a sequence position (and, for a heterodimer, one of the two chains), then generate up to three substitutions at that position. To limit simulation of conservative substitutions, we require that the wild-type residue and its three substitutes span at least three classes under the Murphy 10 reduced alphabet \citep{murphy2000simplified}. A further random subset of systems is duplicated with an unchanged sequence and a different terminal chemistry. This yields 28,344 point mutants of 9,490 parent systems and 1,798 terminal variants.

\subsection{The simulated set}

\begin{figure}[t]
    \centering
    \includegraphics[width=\textwidth]{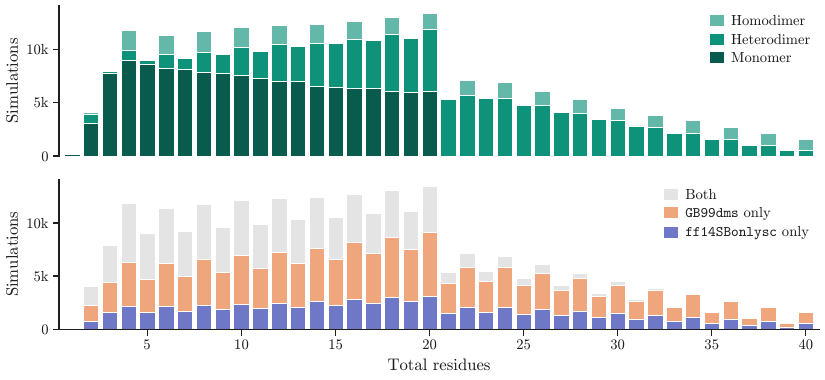}
    \caption{{\bf ReplixDB contains monomers and dimers simulated with the \texttt{GB99dms} and \texttt{ff14SBonlysc} force fields.} The system classes (above), and force fields (below).}
    \label{fig:simulations-ff-type}
\end{figure}

Each system is assigned to one or both of our chosen force fields. The overlap is provided for the study of force field artefacts and the training of force-field-transferable generative models. We begin by uniformly allocating 65\% to \texttt{GB99dms} and 35\% to \texttt{ff14SBonlysc}; we favour \texttt{GB99dms} as most of these peptides are expected to be disordered. As the cost of a simulation rises steeply with system size, the probability of a repeat decays linearly with the total number of residues, from 30\% for the single-residue monomers to zero at 35-residue dimers. Mutants deviate from this schedule: 10,934 of the 19,283 with at most 20 residues have both force fields, with no mutant of more than 20 residues simulated twice. In total, 44,707 of the 233,179 systems are simulated with both force fields, giving 277,886 simulations; the systems comprise 105,839 monomers, 24,828 homodimers and 102,512 heterodimers. See \cref{fig:simulations-ff-type} for the class and force field assignment distributions.

\section{Analysis}

\begin{figure}[!t]
    \centering
    \includegraphics[width=\textwidth]{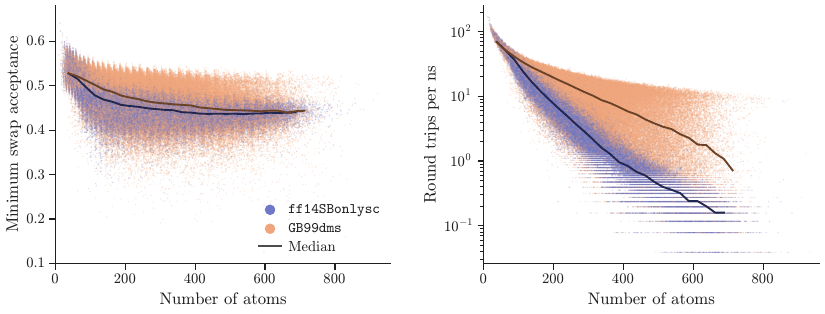}
    \caption{{\bf Swap rates are maintained across system size, but round-trip rates fall steeply.} Each point is one of the 277,886 simulations. Left: the minimum (over all adjacent rungs) swap acceptance on the ladder against the number of atoms. Right: round trips per \si{\ns} of simulation (bottom rung, \SI{4}{\fs}) against the number of atoms, on a logarithmic axis. The 72 simulations with no round trip are not shown.}
    \label{fig:sampling} %
\end{figure}%

We summarise a selection of statistics recorded for every simulation, from the behaviour of the REMD sampler to the ensemble properties of the coldest rung. These and the full set of statistics are released alongside the trajectories.

\subsection{Sampling}

\Cref{fig:sampling} shows that the ladder of \(1.55\sqrt{\natoms}\) rungs maintains healthy minimum-pair swap acceptance, with a median of 0.46, and exceeding 0.30 for 99.9\% of simulations; the ladder is not the bottleneck at any size we simulate. The round-trip rate nonetheless falls by around three orders of magnitude from the smallest to the largest systems, which far exceeds the decay expected from the increase in rung count alone. Even so, 62\% of simulations have every replica complete a round trip, 87\% have at least half, and only 72 have none.

\subsection{Ensemble properties}
\label{sec:ensemble_properties}

\begin{figure}[!t]
    \centering
    \includegraphics[width=\textwidth]{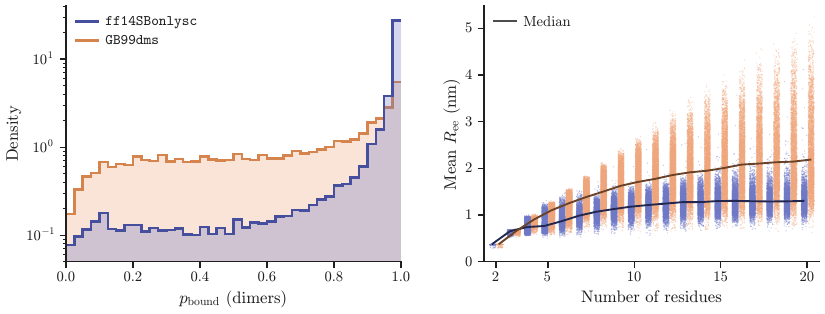}
    \caption{{\bf The two force fields differ markedly in dimer association and chain extension.} Statistics of the coldest rung (\SIrange{295}{310}{\kelvin}). Left: the distribution over dimers of \(\pbound\), the fraction of frames with any two atoms of different chains within \SI{0.4}{\nm}, for each force field, with a logarithmic density axis. Right: the mean end-to-end distance of monomers against the number of residues; each point is one simulation.}
    \label{fig:chemistry}
\end{figure}

To characterise the diversity of conformations and interactions across ReplixDB, in \cref{fig:chemistry} we examine two observables on the lowest-temperature rungs: (i) the mean end-to-end distance $R_\mathrm{ee}$ of the monomers; (ii) the bound fraction $\pbound$ of the dimers.\footnote{$\pbound$ is defined as the fraction of frames where any two atoms of separate chains are within \SI{0.4}{\nm}.} Both observables vary substantially across systems and between force fields. Dimers simulated under \texttt{ff14SBonlysc} are almost always bound, with most of the density at \(\pbound \approx 1\). In contrast, \texttt{GB99dms} places several-fold more density on partially bound and unbound dimers, with a flat tail between 0.1 and 0.8. For monomers, the median end-to-end distance under \texttt{ff14SBonlysc} plateaus near \SI{1.3}{\nm} beyond around ten residues, indicating compact structures, whereas under \texttt{GB99dms} it continues to grow with length, reaching \midtilde\SI{2.2}{\nm} at 20 residues. The reported values, as with any observables derived from MD, are subject to uncertainty arising from finite sampling. In \Cref{app:ensemble_prop}, we assess the consistency of these observables along different portions of the trajectories.  Whilst agreement between blocks does not guarantee accurate estimation of the equilibrium properties---relevant regions of conformational space can remain unsampled \citep{romo2014unknown}---disagreement can reveal instances of insufficient sampling. We encourage users of ReplixDB to consider this uncertainty when analysing ensemble properties derived from the simulations.

\section{Related work}

\paragraph{Molecular simulation} Ours is not the first work to implement molecular simulation pipelines in deep learning frameworks; prior efforts include those in PyTorch \citep{doerr2021torchmd, cohen2025torchsim} and JAX \citep{jaxmd2020}. However, to our knowledge no prior work provides a fully on-device REMD pipeline that batches across heterogeneous biomolecular systems. \citet{kumar2020massively} exploit (replica, system, seed) GPU-parallelism in the context of spin-glass disordered systems, and inspire the title of our manuscript. \mbox{apoCHARMM} \citep{prasad2025apocharmm} is perhaps the closest prior work, providing a CUDA/C++ engine for Hamiltonian replica exchange. However, we note that the public implementation of apoCHARMM propagates its replicas sequentially and uses host-driven swap logic. In concurrent work \citet{kapil2026plumed} build on JAX MD to provide on-device metadynamics routines, with a focus on materials science, albeit without support for batching over heterogeneous systems. Additionally, \citet{leaverfay2026tmolgpuacceleratedimplementationrosetta} is a related concurrent work, in which the Rosetta energy function is ported to PyTorch.

\paragraph{Datasets} The closest prior datasets are the implicit-solvent peptide collections Timewarp \citep{klein2023timewarp} and ManyPeptidesMD \citep{tan2026amortized}. These consider only single chains of at most eight residues, and provide only single-temperature, unbiased MD, which limits the extent of mode exploration achieved. \citet{mccallum2026langevin} found that even the \SI{5}{\us} ManyPeptidesMD test trajectories missed some macrostates, raising concerns for its \SI{200}{\ns} training trajectories. ReplixDB is greater in scope (interactions), breadth (more systems), and sampling depth (REMD) than these prior datasets. MDGen \citep{jing2024generative} is a dataset comparable to Timewarp and ManyPeptidesMD, simulated in explicit solvent. The fast-folding dataset \citep{lindorff2011fast} again employs explicit solvent and prioritises depth (long simulation) for a small set of twelve mini-proteins. At larger scale, mdCATH \citep{mirarchi2024mdcath} and ATLAS \citep{vander2024atlas} supply simulations of CATH domains and PDB protein chains; however, as relatively short simulations of globular proteins, they have been reported not to undergo large conformational rearrangements at near-native temperatures \citep{kapusniak2026mars,abrudan2026multi}. Likely the largest simulation dataset is the over \SI{200}{\ms} of simulation used to train BioEmu \citep{lewis2025scalable}, which likewise prioritises folded proteins and is only partly publicly available. For disordered sequences, IDRome \citep{tesei2024conformational} provides ensembles of 28,058 human disordered regions, albeit not at all-atom resolution. As far as we are aware, no prior dataset includes a number of peptide dimer simulations comparable to that of ReplixDB (127,340); \citet{charron2025navigating} includes approximately 1,200 dimers of single residues and dipeptides. Another interaction dataset focuses on protein--ligand complexes \citep{siebenmorgen2024misato}, with relatively short (\SI{10}{\ns}) unbiased MD simulations.

\section{Conclusion}

In this work we have addressed the problem of generating conformational ensembles for large numbers of peptides, both in isolation and as dimers. We have presented Replix, a JAX implementation of REMD that batches over both temperature rungs and heterogeneous systems, with fused Pallas force and constraint kernels and a fully on-device simulation loop. We apply Replix to generate ReplixDB: 277,886 REMD simulations of 233,179 peptide systems, including 127,340 dimers, under two modern implicit-solvent force fields, at an estimated cost 93\% lower than that of equivalent simulation via OpenMM / OpenMMTools.

Whilst ReplixDB represents a new scale of peptide interaction dataset, it inherently suffers from the two sources of error present in any simulation: the physical approximations of the force field and solvent model, and the depth of sampling \citep{bonomi2017principles}. On sampling, with a fixed budget we have preferred the coarse approximation to numerous peptide ensembles over the confirmed equilibration of a few. The steep fall in round-trip rates with system size, despite swap acceptance remaining high, illuminates an opportunity for learned methods to yield measurable progress beyond classical enhanced samplers. On the force field, ReplixDB encodes the biases of current physical approximations, and thus offers a natural starting point both for relabelling at higher levels of theory and as prior information for the determination of more accurate ensembles through the integration of experimental data. Such ensembles, together with calculations at higher levels of theory, could in turn be used to improve the physical accuracy of these force fields. The simulations of 44,707 systems with two different force fields, together with those of 28,344 point mutants, further allow us to probe the extent to which the sequence dependence of peptide interactions is robust to this choice. Where deeper sampling of selected systems is required, the efficiency of Replix makes it correspondingly cheaper to obtain. We anticipate that Replix and ReplixDB will further enable the development of physics-based and machine-learning methods to understand and predict how the sequence of a peptide determines its conformations and interactions.

\section*{Acknowledgements}

We thank Kirill Neklyudov, Karsten Kreis, Kieran Didi, Majdi Hassan and Niklas Rindtorff for helpful discussions. We also thank Hugging Face for an academic storage grant. Finally, we are grateful to the authors and contributors of OpenMM and OpenMMTools, whose force field and replica exchange reference implementations made this work possible.

This research is partially supported by the EPSRC Turing AI World-Leading Research Fellowship No. EP/X040062/1 and EPSRC AI Hub No. EP/Y028872/1. AITHYRA is supported by the Austrian Academy of Sciences and the not-for-profit Boehringer Ingelheim Stiftung. S.P.O. is supported by the Una and Derek Finlay scholarship. S.S. acknowledges the support of a CANSSI CRT grant and an NSERC Discovery Grant. This research was enabled in part by computational resources provided by the Digital Research Alliance of Canada (\url{https://alliancecan.ca}) and Mila (\url{https://mila.quebec}).

\clearpage
\bibliographystyle{plainnat}
\bibliography{bib}
\clearpage

\appendix
\crefalias{section}{appendix}
\crefalias{subsection}{subappendix}

\section{Replix batching and benchmarking}
\label{app:replix}

\subsection{System batching}
\label{app:batching}

A batch holds \(K\) REMD instances (potentially of different systems), each with the same number of temperature rungs \(R\). Every system is padded with ghost atoms to the largest atom count in the batch, rounded up to a multiple of four, \(N_{\mathrm{pad}}\). As force evaluation is dominated by the pairwise terms, the cost of one step of a batch scales approximately with the total number of atom pairs evaluated, \(P = K R N_{\mathrm{pad}}^2\). We fill each batch with the largest number of instances that keeps \(P\) within a budget \(B\), subject to a minimum of three,
\begin{equation}
    K = \max\!\left(3,\ \left\lfloor \frac{B}{R\,N_{\mathrm{pad}}^2} \right\rfloor\right),
\end{equation}
with \(B = 2.4 \times 10^{7}\) for \(N_{\mathrm{pad}} < 276\) and \(B = 4.8 \times 10^{7}\) otherwise. The two budgets were chosen from a sweep of throughput against \(P\) on an NVIDIA L40S under the production protocol. Below roughly 276 atoms, throughput is mostly within 5\% of its peak for \(P\) between \(1.2 \times 10^{7}\) and \(2.4 \times 10^{7}\), and tends to fall beyond; larger systems show a broad peak for \(P\) between \(3.6 \times 10^{7}\) and \(6.5 \times 10^{7}\). Systems are sorted by size before batch allocation, such that the systems have similar atom counts and little computation is spent on padding.

\subsection{Throughput measurement}
\label{app:throughput}

\paragraph{Setup} We take 100 batches from the ReplixDB \texttt{gb99dms} production set, at padded sizes evenly spaced from 16 to 932 atoms. System-batched Replix runs the whole batch in one process. Where production had too few distinct systems to fill a batch to the budget (the shortest sequences), we fill it by repeating the same systems with different random seeds, an equal number of times each. The other three methods run a representative system from the batch, taken as the system whose atom count is closest to the batch mean: Replix and single-process OpenMM run one instance of it, and OpenMM under MPS runs four. All four methods are run in sequence for a given batch on the same NVIDIA L40S.

\paragraph{Protocol} For all methods we use the production protocol, with the time step changed to \SI{2}{\femto\second} on every rung. This comprises hydrogen mass repartitioning, constrained bonds to hydrogen, the chirality, peptide bond and dimer restraints of \cref{app:restraints}, a geometric ladder from \SI{300}{\kelvin} to \SI{1000}{\kelvin} with the number of rungs of the batch, swap attempts every 125 steps, a Langevin collision rate of \SI{1}{\per\pico\second}, and frames written at the production interval. Replix runs in mixed precision with the Pallas kernels and the on-device loop. OpenMM uses the \texttt{openmmtools} \texttt{ReplicaExchangeSampler} with neighbour swaps in deterministic even--odd order and \texttt{LangevinDynamicsMove}, on the CUDA platform in single precision.

\paragraph{Timing and metric} We time wall-clock seconds per REMD iteration, consisting of 125 steps, the swap attempt and any output. Minimisation and 20 warm-up iterations are excluded for all methods. For Replix a further untimed block of 200 iterations absorbs compilation, and the following 200 are timed; for OpenMM 100 iterations are timed. Throughput is the number of replica-steps per second, \(K R \times 125\) divided by the time per iteration, and the throughputs of the four MPS processes are summed. \Cref{fig:speedup-vs-atoms} reports this relative to OpenMM with one system per GPU for the same batch, against the mean atom count.

\clearpage
\section{Additional simulation details}

\subsection{Restraint details}
\label{app:restraints}

Following \citet{nam2026enhancing} we apply our restraints via flat-bottom harmonic potentials applied to the selected (improper) torsions,
\begin{equation}
U_{\mathrm{res}}(\theta) = \tfrac{1}{2}\,k\,\max\!\left(0,\ \min(\Delta\theta,\ 360^\circ - \Delta\theta) - \delta\right)^2,
\qquad \Delta\theta = |\theta - \theta_0|,
\end{equation}
with force constant \(k = \SI{576.5}{\kilo\calorie\per\mole\per\radian\squared}\) (\(\SI{25.0}{\electronvolt\per\radian\squared}\)); the potential is zero for angles within a tolerance \(\delta\) of the target \(\theta_0\).

\paragraph{Chirality} For every \(\mathrm{C}_\alpha\) stereocentre we restrain the improper torsions
\((\mathrm{C}_\alpha, \mathrm{N}, \mathrm{C}, \mathrm{C}_\beta)\) to \(\theta_0 = +35^\circ\) and
\((\mathrm{C}_\alpha, \mathrm{N}, \mathrm{C}, \mathrm{H}_\alpha)\) to \(\theta_0 = -35^\circ\), the values for an
L-amino acid in ideal tetrahedral geometry. Glycine lacks a chiral centre at the \(\mathrm{C}_\alpha\) and hence receives no restraint. The \(\mathrm{C}_\beta\) stereocentres of
threonine and isoleucine are restrained in the same way, using \((\mathrm{C}_\beta, \mathrm{C}_\alpha, \mathrm{O}_{\gamma 1}, \mathrm{C}_{\gamma 2})\) and \((\mathrm{C}_\beta, \mathrm{C}_\alpha, \mathrm{O}_{\gamma 1}, \mathrm{H}_\beta)\) for threonine, and \((\mathrm{C}_\beta, \mathrm{C}_\alpha, \mathrm{C}_{\gamma 1}, \mathrm{C}_{\gamma 2})\) and \((\mathrm{C}_\beta, \mathrm{C}_\alpha, \mathrm{C}_{\gamma 1}, \mathrm{H}_\beta)\) for isoleucine. The tolerance in all cases is \(\delta = 25^\circ\), so each improper torsion moves freely within \([10^\circ, 60^\circ]\) (or \([-60^\circ, -10^\circ]\)).

\paragraph{Peptide bond} Every non-prolyl backbone torsion
\(\omega = (\mathrm{C}_{\alpha,i}, \mathrm{C}_i, \mathrm{N}_{i+1}, \mathrm{C}_{\alpha,i+1})\) is restrained to
\(\theta_0 = 180^\circ\) (\textit{trans}) with \(\delta = 80^\circ\), such that the restraint is inactive for \(|\omega| \geq 100^\circ\).
Prolyl bonds are left unrestrained. At capped termini the methyl carbon of the cap stands in for \(\mathrm{C}_\alpha\); the bond to a C-terminal -NH\(_2\) has no such atom and is not restrained.

\paragraph{Dimer restraint} The two chains of a dimer are held together by a flat-bottom harmonic restraint on the distance between their centres of mass (CoM),
\begin{equation}
U_{\mathrm{CoM}} = \tfrac{1}{2}\,k_{\mathrm{CoM}}\,\max\!\left(0,\ |\mathbf{r}_A - \mathbf{r}_B| - r_0\right)^2,
\end{equation} 
with \(k_{\mathrm{CoM}} = \SI{239.0}{\kilo\calorie\per\mole\per\nano\metre\squared}\) (\(\SI{1000}{\kilo\joule\per\mole\per\nano\metre\squared}\)). The chains are unbiased within the sphere of radius \(r_0\), setting the concentration. We take \(r_0 = \max\bigl(f\,(R_A + R_B),\ \SI{2.5}{\nm}\bigr)\), where \(R = \SI{0.2}{\nm} \times \nres^{0.6}\) is the random-coil radius of gyration of a chain of \(\nres\) residues (caps are in this case counted as residues), and \(f\) is drawn uniformly from \([2.2, 2.4]\) per system. This corresponds to a concentration of approximately \SI{25}{\milli\molar} for the smallest dimers, falling to \SI{2}{\milli\molar} for the largest.

\subsection{Released data}
\label{app:released-data}

\paragraph{Frames} Positions are saved every 12,500 integration steps for the $3.125 \times 10^{6}$-step simulations and every 25,000 for the $6.25 \times 10^{6}$-step simulations, giving 250 frames per replica. All rungs are stored; the annealing phase and velocities are not.

\paragraph{X--H bond lengths} The simulations constrain every bond involving hydrogen to its equilibrium length. In the released frames each such length is resampled from the unconstrained force field, at the temperature of the frame, by the independence Metropolis sampler of \cref{alg:xh}. Each hydrogen moves only along its bond, hence heavy atoms, angles and torsions are unchanged. The target is the conditional density of the bond lengths given the remainder of the frame, \(\exp(-U / \kB T) \prod_b r_b^2\). The proposal is the harmonic bond distribution of the force field itself, with its mean shifted by the force exerted on the hydrogen by the remainder of the system. We use \(n_{\mathrm{steps}} = 5\) steps for systems of up to 20 residues and \(n_{\mathrm{steps}} = 8\) otherwise. The resampling requires at most ten energy evaluations per stored frame, against the 12,500 or more integration steps simulated between frames, and was run on central processing units alone. The cost of this post-processing is thus far lower than the gain of simulating with constraints at a larger time step.

\begin{algorithm}[h]
    \caption{X--H bond length resampling}
    \label{alg:xh}
    \begin{algorithmic}[1]
        \Require frame \(x\) at temperature \(T\); bonds \(b = 1, \dots, B\) involving hydrogen, with equilibrium length \(r^0_b\) and force constant \(k_b\); unconstrained potential \(U\); number of steps \(n_{\mathrm{steps}}\)
        \State \(u_b \gets\) unit vector of bond \(b\) in \(x\), from the heavy atom to the hydrogen
        \State \(F_b \gets\) force on the hydrogen of bond \(b\) along \(u_b\) at \(x\), excluding the term of the bond itself
        \State \(\mu_b \gets r^0_b + F_b / k_b + 2 \kB T / (k_b r^0_b)\), \quad \(\sigma_b^2 \gets \kB T / k_b\)
        \State \(x(r)\) denotes \(x\) with each hydrogen placed at distance \(r_b\) from its heavy atom along \(u_b\)
        \State \(\log w(r) \gets -U(x(r)) / \kB T + \sum_b 2 \log r_b + \sum_b (r_b - \mu_b)^2 / (2 \sigma_b^2)\) 
        \State draw \(r_b \sim \mathcal{N}(\mu_b, \sigma_b^2)\) for every bond
        \For{\(s = 1, \dots, n_{\mathrm{steps}}\)}
            \State draw \(r'_b \sim \mathcal{N}(\mu_b, \sigma_b^2)\) for every bond
            \State with probability \(\min\bigl(1, w(r') / w(r)\bigr)\) set \(r \gets r'\)
        \EndFor
        \State \Return \(x(r)\)
    \end{algorithmic}
\end{algorithm}

\clearpage

\section{System selection details}
\label{app:sequence-selection}

This appendix provides further details on the construction of the systems described in \cref{sec:systems}. We write \(L\) for the number of residues in a chain.

\subsection{Candidate pool}
\label{app:pool}

We construct a candidate pool from natural and synthetic sources. Fragments of intrinsically disordered regions from IDRome \citep{tesei2024conformational} provide sequences representative of naturally occurring disordered protein chemistry, whilst UniRef50 \citep{suzek2015uniref} provides broader coverage of natural protein sequence space, including the full structure-to-disorder continuum \citep{hsu2020order}. These are supplemented with synthetic sequences that populate sparsely represented compositions: rearrangements of identical compositions that isolate the effects of residue patterning, and deliberately constructed physicochemical extremes. \Cref{tab:pool} lists the sources of the candidate pools for \(L = 4\) to \(20\). A sequence generated by several sources is kept once, such that the merged pool holds 3,152,867 unique sequences, from 92,926 at \(L = 4\) to 201,396 at \(L = 20\).

\begin{table}[h]
    \centering
    \caption{Sources of the candidate pool, with the number of sequences contributed per length.}
    \label{tab:pool}
    \small
    \begin{tabular}{@{}lp{8.4cm}r@{}}
        \toprule
        Source & Construction & Per length \\
        \midrule
        IDRome & Random windows of IDRome sequences. & 36,000 \\
        \addlinespace
        UniRef50 & Random windows of UniRef50 cluster representatives, split by clade: Metazoa 70\%, other eukaryotes 20\%, Bacteria 5\%, Archaea 5\%. & 40,892--99,938 \\
        \addlinespace
        Composition & Residues drawn independently at natural amino-acid frequencies, and compositions drawn from Dirichlet distributions with \(\alpha = 1\) and \(\alpha = 0.3\); 30,000 are kept by maximin selection over the composition descriptors. & 15,268--30,000 \\
        \addlinespace
        Patterning (\(L \geq 8\)) & 750 compositions, each with 20 arrangements of its residues chosen by maximin selection over the patterning descriptors. & 14,885--15,000 \\
        \addlinespace
        Extremes & Homopolymers and near-homopolymers; polyelectrolytes; random, blocky and alternating polyampholytes; aromatic-rich sequences; sticker-free sequences; G- and P-tracts; sequences of high net charge; polar, weakly interacting sequences. & 766--20,458 \\
        \bottomrule
    \end{tabular}
\end{table}

\subsection{Sequence descriptors}
\label{app:descriptors}

Our choice of sequence descriptors is motivated by studies of intrinsically disordered proteins, in which conformational ensembles and intermolecular interactions are strongly influenced by amino-acid composition and the linear arrangement of residues along the chain, collectively referred to as the sequence grammar \citep{wang2018molecular,saar2021learning}. For instance, the fraction of charged residues (FCR) and the net charge per residue (NCPR) determine the balance between electrostatic attraction and repulsion. Even at fixed amino-acid composition, the degree of mixing or segregation of charged residues along the chain has been demonstrated to substantially alter essential polymeric properties such as chain extension \citep{das2013conformations,sawle2015theoretical}. Similarly, aromatic residues engage in favourable interactions with a broad range of amino acids, forming particularly strong aromatic--aromatic $\pi$--$\pi$ and cation--$\pi$ interactions \citep{wang2018molecular,joseph2021physics}. Both the abundance of aromatic residues and their patterning along the sequence have been shown to modulate intramolecular compaction and intermolecular association, with uniformly distributed aromatic residues favouring liquid--liquid phase separation over aggregation in prion-like domains \citep{martin2020valence}.

\subsubsection{Definitions}

Let \(s = (s_1, \dots, s_L)\) be a sequence of \(L\) residues, where \(s_i\) is the type of residue \(i\). We write a set of residue types as the string of its one-letter codes, such that \(\mathrm{KR} = \{\mathrm{K}, \mathrm{R}\}\), and let \(N_X\) denote the number of residues whose type is in the set \(X\); for example, \(N_{\mathrm{KR}}\) is the number of lysines and arginines.

\paragraph{Composition} The 20 composition descriptors are the fractions of each residue type \(a\),
\begin{equation*}
    p_a = \frac{N_a}{L}.
\end{equation*}

\paragraph{Physicochemical} The physicochemical descriptors, defined in \cref{tab:physicochemical}, summarise the composition by chemical properties. The hydropathy is normalised by 4.5, the largest absolute value on the Kyte--Doolittle scale \citep{kyte1982simple}, and the entropy by \(\log 20\), its maximum.

\begin{table}[h]
    \centering
    \caption{The nine physicochemical descriptors. \(N_X\) is the number of residues whose type is in the set \(X\), \(p_a\) the fraction of residue type \(a\), and \(h_a\) its Kyte--Doolittle hydropathy.}
    \label{tab:physicochemical}
    \small
    \renewcommand{\arraystretch}{1.8}
    \begin{tabular}{@{}ll@{}}
        \toprule
        Descriptor & Definition \\
        \midrule
        Net charge per residue & \(\NCPR = (N_{\mathrm{KR}} - N_{\mathrm{DE}}) / L\) \\
        Fraction of charged residues & \(\FCR = (N_{\mathrm{KR}} + N_{\mathrm{DE}}) / L\) \\
        Hydropathy & \(\frac{1}{4.5\,L} \sum_{i=1}^{L} h_{s_i}\) \\
        Aromatic fraction & \(N_{\mathrm{FYW}} / L\) \\
        Glycine fraction & \(N_{\mathrm{G}} / L\) \\
        Proline fraction & \(N_{\mathrm{P}} / L\) \\
        Polar fraction & \(N_{\mathrm{STNQHC}} / L\) \\
        Entropy & \(-\frac{1}{\log 20} \sum_{a} p_a \log p_a\) \\
        Largest residue fraction & \(\max_a\, p_a\) \\
        \bottomrule
    \end{tabular}
\end{table}

The physicochemical descriptors are functions of the composition alone. This redundancy is intentional: under a distance on the residue fractions alone every substitution is equally distant, whilst exchanging lysine for arginine changes a peptide far less than exchanging lysine for aspartate. Including the physicochemical descriptors places chemically similar compositions closer together, such that selection favours diversity in chemical properties as well as in sequence. For the seven descriptors that are linear in \(p_a\), this is equivalent to a reweighting of the composition distance.

\paragraph{Patterning} Sequences are additionally given six patterning descriptors; these depend on the order of the residues, not only on their counts. All six are built from per-residue flags, of which there are two kinds. The charge flag is
\begin{equation}
    q_i = \begin{cases} +1 & \text{if } s_i \in \mathrm{KR}, \\ -1 & \text{if } s_i \in \mathrm{DE}, \\ \phantom{+}0 & \text{otherwise,} \end{cases}
\end{equation}
and the membership flag of a set of residue types \(X\) is
\begin{equation}
    m^X_i = \begin{cases} 1 & \text{if } s_i \in X, \\ 0 & \text{otherwise.} \end{cases}
\end{equation}

The first patterning descriptor is the sequence charge decoration \citep{sawle2015theoretical},
\begin{equation}
    \SCD = \frac{1}{L} \sum_{i < j} q_i\, q_j\, |j - i|^{1/2}.
\end{equation}

The remaining five measure how strongly a group of residues is clustered along the chain, via a windowed simplification of the \(\kappa\) parameter of Das and Pappu \citep{das2013conformations}. There is one for each of five flags \(f\): the charge flag \(q\), and the membership flags \(m^X\) of the aromatic (\(X = \mathrm{FYW}\)), hydrophobic (\(X = \mathrm{AVLIMF}\)), glycine (\(X = \mathrm{G}\)) and proline (\(X = \mathrm{P}\)) residues. Let \(\bar{f}_k\) be the mean of \(f\) over the window of \(w = \max(2, \lfloor L/3 \rfloor)\) consecutive residues starting at position \(k\),
\begin{equation}
    \bar{f}_k = \frac{1}{w} \sum_{i=k}^{k+w-1} f_i, \qquad k = 1, \dots, L - w + 1.
\end{equation}
The descriptor is the variance of the window means relative to the variance of the flag itself,
\begin{equation}
    \kappa_f = \frac{\mathrm{Var}_k\!\left(\bar{f}_k\right)}{\mathrm{Var}_i\!\left(f_i\right)},
\end{equation}
which is zero for an evenly mixed group, and larger for a clustered one. We set \(\kappa_f = 0\) when fewer than two residues differ from the most common flag value, as such a sequence has no arrangement to describe.

\subsection{Farthest point sampling}
\label{app:minimax}

\paragraph{Metric} Sequences are compared by Euclidean distance over the aforementioned descriptors. The composition descriptors are used unscaled. The patterning descriptors have long upper tails; each is therefore replaced by its empirical cumulative distribution over the candidate pool, and the six are scaled such that their total variance equals that of the composition descriptors. Below eight residues there is little freedom of arrangement, hence only \(\SCD\) is used as a tie-break for sequences with equal composition and physicochemical labels.

\paragraph{Maximin selection} Given candidates \(\mathcal{X}\), a set \(S\) of sequences already selected and the distance \(d\) above, we repeatedly add
\begin{equation}
    x^{\star} = \arg\max_{x \in \mathcal{X} \setminus S}\ \min_{s \in S} d(x, s)
\end{equation}
to \(S\). Each maximin stage is initialised with all earlier selections, including those of the uniform stage, and thus fills the regions those selections left empty. The final stage is the only one with access to the synthetic sources; for \(L \geq 11\) it selects exclusively synthetic sequences, whilst at shorter lengths natural candidates remain competitive.

\subsection{Structure-driven sampling}
\label{app:structural}

Our sequence descriptors do not  explicitly capture the structural preferences of a sequence or the topology of its accessible conformations. We therefore complement sequence-driven selection with fragments from experimentally determined structured protein domains in CATH \citep{waman2025cath}, spanning helices, extended strands, $\beta$-hairpins, turns and PPII conformations. Although these fragments need not retain their native structures in isolation, their inclusion enriches the dataset for sequences compatible with diverse backbone conformations. We additionally include chameleon sequences \citep{li2015chseq}, which have been observed to adopt distinct secondary structures in different protein contexts, providing particularly challenging systems for studying the extent to which competing conformational preferences
are encoded in short peptide sequences.

For each sequence length $L$ from 6 to 20, we construct a pool of structure-driven candidates from all contiguous subsequences of CATH domains. Using the DSSP annotations of the parent domain, each candidate is assigned to the first structural class whose criteria it satisfies in \cref{tab:cath-classes}. We assign a sampling weight to each structural class in proportion to the square root of its relative per-length frequency. Within each class, candidates are selected by maximin selection over their DSSP state fractions. The chameleon sequences are of lengths six to eight \citep{li2015chseq}, hence do not require windowing and are sampled directly.

\begin{table}[h]
    \centering
    \caption{Structural classes of a window of \(L\) residues, in order of precedence, with the number of chains of each class in ReplixDB. Helix pools the DSSP states H, G and I, and strand pools E and B.}
    \label{tab:cath-classes}
    \small
    \begin{tabular}{@{}lp{9.3cm}r@{}}
        \toprule
        Class & Rule & Chains \\
        \midrule
        \(\beta\)-hairpin & Two strand blocks of at least 3 residues, separated by a loop of 2 to 6 residues and joined by at least one antiparallel bridge. & 2,752 \\
        Helix & Longest helical run of at least \(\lceil 0.75L \rceil\) residues. & 3,865 \\
        Strand & Exactly one strand block, of at least \(\max(3, \lceil 0.6L \rceil)\) residues. & 3,565 \\
        PPII & A contiguous run of DSSP state P of at least \(\max(3, \lceil 0.5L \rceil)\) residues. & 803 \\
        Turn & Less than half helix, less than half strand, and at least \(\lceil 0.3L \rceil\) residues covered by \(\beta\)-turns. & 4,208 \\
        Other & None of the above. & 4,207 \\
        \bottomrule
    \end{tabular}
\end{table}

\subsection{System allocation}
\label{app:system-alloc}

Diversity in single-chain sequence space does not guarantee diversity in intermolecular interactions.
We therefore construct both homo- and heterodimers, including systematic pairings of physicochemically extreme sequences.
Together with point mutations and variations in terminal chemistry, these systems enable investigations of how changes in molecular composition, sequence patterning and interaction partners reshape peptide conformational ensembles and association behaviour.
The following sections describe the construction and allocation of these systems.

\paragraph{Roles and pairing} Approximately 20\% of monomer chains also appear in a dimer, 40\% of homodimer chains also appear in a heterodimer, and 20\% of heterodimer chains appear in two heterodimers. A maximin selection places its most widely spread sequences first; chains are therefore dealt to the roles one at a time in selection order, such that no role receives better coverage than another. Each use of a heterodimer chain is assigned at random to a cell \((L_1, L_2)\), within which the chains of the two lengths are matched uniformly at random. Chains of one to three residues are instead paired with replacement, as there are too few to use each only once.

\paragraph{Extreme dimers} The extreme sequences are grouped into eleven families: homopolymers; positively charged; negatively charged; random, blocky and alternating polyampholytes; aromatic-rich; G-tracts; P-tracts; sticker-free; and weakly interacting. The families are not distinct below six residues, hence the extreme dimers are restricted to chains of \(L \geq 6\). For each cell we construct a grid of every pairing of families, from which systems are sampled uniformly. All 66 pairings of families are represented in ReplixDB, and the extreme dimers constitute approximately 4.5\% of the heterodimers with both chains of \(L \geq 6\).

\paragraph{Terminal chemistry} \Cref{tab:termini-mix} gives the frequencies of the six terminal chemistries for chains of \(L \geq 4\), which are assigned at random. CATH windows are treated as natural, and the chains of the extreme dimers as synthetic.

\begin{table}[h]
    \centering
    \caption{Frequency of each terminal chemistry for chains of \(L \geq 4\).}
    \label{tab:termini-mix}
    \begin{tabular}{llrr}
        \toprule
        N-terminus & C-terminus & Natural & Synthetic \\
        \midrule
        H- & -OH & 10\% & 20\% \\
        H- & -NHMe & 5\% & 10\% \\
        H- & -NH\(_2\) & 5\% & 10\% \\
        Ac- & -OH & 10\% & 20\% \\
        Ac- & -NHMe & 35\% & 20\% \\
        Ac- & -NH\(_2\) & 35\% & 20\% \\
        \bottomrule
    \end{tabular}
\end{table}

\paragraph{Mutants} Approximately 5\% of the systems with a chain of at least four residues are selected as parents of point mutants. For each, three distinct substitutions at a single position are drawn uniformly from the 19 other amino acids, and redrawn until the wild-type residue and its substitutes span at least three classes of the Murphy 10-letter alphabet \citep{murphy2000simplified}: LVIM, C, A, G, ST, P, FYW, EDNQ, KR and H. A further 1\% of the remaining systems are each duplicated once, with the terminal chemistry of one chain redrawn uniformly from the five other chemistries.

\clearpage

\section{Additional analysis of ensemble properties}
\label{app:ensemble_prop}

To characterise the statistical uncertainty, arising from finite sampling, of the ensemble properties in \cref{sec:ensemble_properties}, we compare estimates (mean over frames) of each observable (\(\pbound\) for dimers and \(R_{\mathrm{ee}}\) for monomers) obtained from different portions of the coldest-rung frames of each simulation. First we compare the estimates from the first and second halves of the simulation \citep{lyman2006ensemble}; discordance between the two would indicate that this observable has not equilibrated over the length of the simulation. Second, we perform block averaging \citep{flyvbjerg1989error}, partitioning the frames into four contiguous blocks and estimating the standard error of the mean (SEM) as
\begin{equation}
    \mathrm{SEM} = \frac{s_{\mathrm{blocks}}}{\sqrt{4}},
    \label{eq:sem}
\end{equation}
where \(s_{\mathrm{blocks}}\) is the sample standard deviation of the four block estimates (\(\bar{x}_1, \dots, \bar{x}_4\)).

\begin{figure}[!t]
    \centering
    \includegraphics[width=\textwidth]{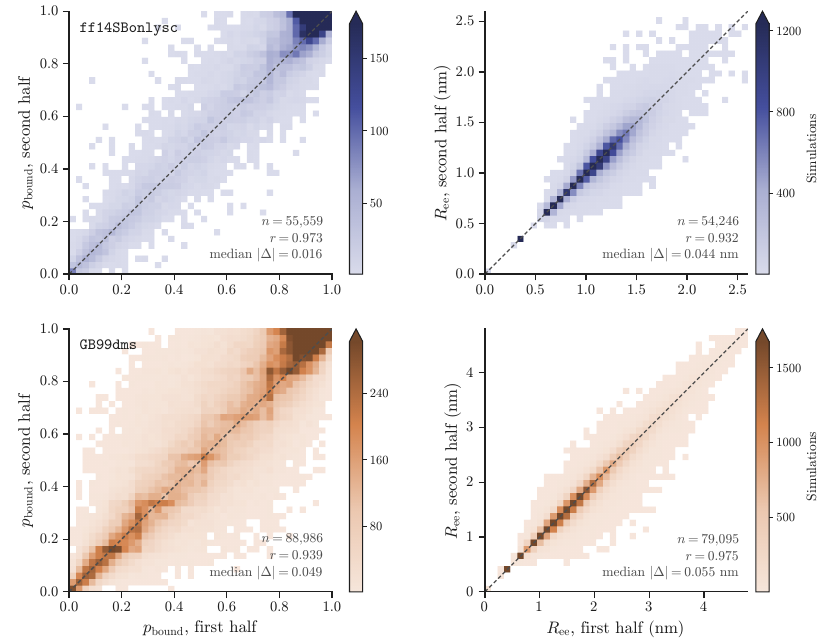}
    \caption{{\bf Consistency of coldest-rung observables over two halves of the simulation.} 2D histograms of first- and second-half estimates (averages) of dimer \(\pbound\) (left) and monomer \(R_{\mathrm{ee}}\) (right) for \texttt{ff14SBonlysc} (above) and \texttt{GB99dms} (below).}
    \label{fig:half-consistency}
\end{figure}

\begin{figure}[!t]
    \centering
    \includegraphics[width=\textwidth]{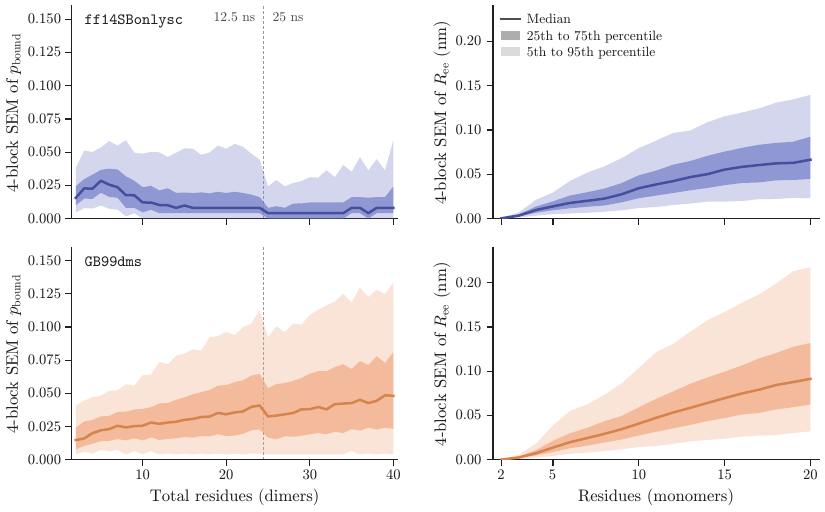}
    \caption{{\bf Standard error of coldest-rung observables against system size.} Standard error of the mean (SEM) (\cref{eq:sem}) of dimer \(\pbound\) (left) and monomer \(R_{\mathrm{ee}}\) (right) for the two different force fields. Lines show the median, and bands the 25th--75th and 5th--95th percentiles; the dotted line marks the doubling of simulation length.}
    \label{fig:sem-by-length}
\end{figure}

Whilst we observe general agreement between the two halves (\cref{fig:half-consistency}), with Pearson correlation \(r \geq 0.93\) and a median absolute difference of at most 0.05 in \(\pbound\) and \SI{0.06}{\nm} in \(R_{\mathrm{ee}}\), we note that a subset of the simulations have estimates that differ across the halves. Furthermore, we find that the SEM of \(R_{\mathrm{ee}}\) grows steadily with chain length under both force fields (\cref{fig:sem-by-length}), with \texttt{GB99dms} being associated with greater uncertainty. Additionally, we find that the SEM of \(\pbound\) grows with the total number of residues under \texttt{GB99dms}, whilst under \texttt{ff14SBonlysc} it remains fairly consistent. We note these measures of uncertainty are themselves unreliable, as correlation between blocks and incomplete conformational exploration can lead to an underestimation of the true sampling error \citep{romo2014unknown}.

\end{document}